\documentclass[review]{elsarticle}
\usepackage{lineno,hyperref}
\usepackage[english]{babel}
\usepackage[numbers]{natbib}
\usepackage{xcolor}
\usepackage{latexsym,amsmath,amssymb,amsbsy,graphicx,geometry}
\modulolinenumbers[5]

\begin{document}
	
	\begin{frontmatter}
		
\title{Influence of Pore-Size Distribution on Mechanical Properties of Porous NiTi Alloys}
		
\author[kfu,ufrc]{B.~N.~Galimzyanov\corref{cor1}}
\cortext[cor1]{Corresponding author}
\ead{bulatgnmail@gmail.com}

\author[kfu]{G.A. Nikiforov}
\ead{nikiforov121998@mail.ru}

\author[tsu]{S.G. Anikeev}
\ead{anikeev\_sergey@mail.ru}

\author[tsu]{N.V. Artyukhova}
\ead{artyukhova\_nad@mail.ru}
	
\author[kfu,ufrc]{A.~V.~Mokshin}
\ead{anatolii.mokshin@mail.ru}
		
\address[kfu]{Kazan Federal University, 420008 Kazan, Russia}

\address[ufrc]{Udmurt Federal Research Center of the Ural Branch of RAS, 426067 Izhevsk, Russia}

\address[tsu]{Tomsk State University, 634050 Tomsk, Russia}

\begin{abstract}
Porous materials differ fundamentally from monolithic solids because their mechanical properties depend critically not only on chemical composition and synthesis/testing conditions but also on pore and solid-matrix morphology. Mechanical tests were performed for the porous NiTi samples with different porosity, during which the Young’s modulus, the yield strength and the ultimate tensile strength were determined. A generalized model was proposed that describes the mechanical properties of porous NiTi over a wide range of porosity and pore sizes: from a situation with micrometer-sized pores that is experimentally accessible to a situation with nanometer-sized pores that is well suited to investigation by molecular dynamics (MD) simulations. This model correctly takes into account the two limiting cases corresponding to the monolithic NiTi without pores and a highly porous system. The obtained results point the way to achieving an optimal balance between desired mechanical properties and porous structure parameters, which contributes to the development of advanced materials.
\end{abstract}

\begin{keyword}
porous NiTi, binary alloy, mechanical properties, porosity, pore morphology
\end{keyword}

\end{frontmatter}

\section{Introduction}

A correct estimation of mechanical properties of porous metallic alloys is an urgent task for modern materials science~\cite{Liu_2014,Thomas_2020,Goyal_2021,Galimzyanov_2021,Anikeev_2023,Dubinin_2023}. The mechanical properties of such materials depend both on the parameters of the porous structure and on the thermodynamic conditions (pressure and temperature) present during the fabrication of the porous samples and the subsequent deformation testing~\cite{Samal_2016,Tehan_2026}. Moreover, the thermodynamic conditions during fabrication directly influence the porosity $\phi$, the pore morphology and the microstructure of the solid matrix of the final porous material. Porosity $\phi$ is the main parameter determining the ratio of void volume to volume of the whole material. Empirical relationships between Young's modulus and strength characteristics and porosity are widely used to describe the mechanical properties. However, different characteristics have been studied unequally. The dependence of the Young's modulus $E$ on the structure of a porous material has been studied much better than that of other mechanical characteristics. For the Young's modulus $E$, rigorous models and empirical relationships have been developed, which can be conventionally divided into several groups. Exponential models, such as the Rossi model, are used to describe porous systems at low concentrations of porosity~\cite{Rossi_1968}:
\begin{equation} \label{eq_Rossi}
	E = E_{0}\exp(1-\alpha\phi).
\end{equation}
Here, $\alpha$ is the parameter that depends on Poisson's ratio. Polynomial models for the modulus $E$ are used at the porosity $\approx0.2$--$0.3$, for example, the equation proposed by Spinner et al.~\cite{Spinner_1963}:
\begin{equation} \label{eq_Spinner}
	E = E_{0}(1-a_{1}\phi+a_{2}\phi^{2}),
\end{equation}
Here, $a_1$ and $a_2$ are the positive fitting coefficients. To take into account the structure of the solid matrix, Gibson and Ashby proposed the following equation~\cite{Gibson_1997}:
\begin{equation} \label{eq_Gibson}
	E = E_0 C_1\frac{I}{l^4},
\end{equation}
where the parameter $C_1$ includes all the geometric constants of proportionality; $I$ is the parameter related to the thickness of the interpore partitions; $l$ is the parameter related to the linear size of pores. Eq.~(\ref{eq_Gibson}) is mainly applicable to simple lattice-like models of porous systems and does not account for the specific features of the void space in complex porous structures. Moreover, in the case of open pores, the dependence of mechanical properties on the size of the solid matrix is reduced here to dependence only on the porosity $\phi$~\cite{Gibson_1997}:
\begin{equation} \label{eq_Gibson2}
	E = E_0 C_1 (1-\phi)^2.
\end{equation}

For the strength characteristics $\sigma$ such as the yield strength and the ultimate tensile strength, separate models are usually employed; these reflect the specific failure mechanisms inherent in different classes of porous materials. The strength properties of brittle porous materials such as ceramics are described by exponential or power-law relationships, including the well-known Ryshkewitch-Duckworth model~\cite{Eichler_2026}:
\begin{equation} \label{eq_Ryshkewitch_Duckworth}
	\sigma = \sigma_{0}\exp(-b\phi).
\end{equation}
Here, $\sigma_{0}$ is the strength of a monolithic material and $b$ is the constant. Another model, proposed by Bal'shin, is also used to describe strength characteristics as functions of the porosity $\phi$~\cite{Balshin_1949}:
\begin{equation} \label{eq_powerlaw_Balshin}
	\sigma = \sigma_{0}(1-\phi)^{m},
\end{equation}
where $m$ is the fitting parameter.

The elastic and strength properties of a porous material can be described by general empirical relationships. This is because both reversible elastic deformation and the onset of irreversible deformation or failure depend primarily on the porosity $\phi$. As the volume of voids increases, the proportion of the solid phase decreases, and the material consequently loses its ability to resist mechanical loads. Therefore, the elastic and strength properties decline with increasing $\phi$ according to a similar law
\begin{equation} \label{eq_sim_law}
	\mathcal{M} = \mathcal{M}_0f(\phi),
\end{equation}
where $\mathcal{M}$ is the set of elastic and strength properties of a porous material, $\mathcal{M}_{0}$ represents the elastic and strength properties of a monolithic material, and $f(\phi)$ is a dimensionless function of porosity. The most common examples of such unified relationships are the Duckworth and Bal'shin equations~\cite{Duckworth_1953,Balshin_1949}:
\begin{equation} \label{eq_Duckworth}
	\mathcal{M} = \mathcal{M}_0\exp(-b\phi),
\end{equation}
\begin{equation} \label{eq_Balshin}
	\mathcal{M} = \mathcal{M}_0(1-\phi)^m.
\end{equation}
Here, $\mathcal{M}$ represents the set of mechanical characteristics of a porous material including Young's modulus, yield strength and ultimate strength; $\mathcal{M}_0$ corresponds to the mechanical characteristics for a monolithic material; $b$ and $m$ are the adjustable parameters in Eqs.~(\ref{eq_Duckworth}) and (\ref{eq_Balshin}).

It is impossible to accurately determine the mechanical properties of a porous material using only one parameter, such as porosity. It is necessary to consider information about the average size of pores and interpore partition thickness, as well as their morphology, which directly influence the ability of a porous material to resist deformation. The source of this information is the size distribution of pores and interpore partitions~\cite{Ban_1995,Kruzic_2016,Monogenov_2022,Brothers_2006,Chen_2023,Khodorenko_2014,Nikiforov_2023}. Recently, for porous carbon and porous titanium it was found that the Young's modulus and the ultimate tensile strength decrease with the increasing average linear size of pores at a fixed porosity~\cite{Kolesnikova_2017,Torres_2017}. Bert suggested the semi-empirical equation, which explicitly accounts for the contribution of porosity and pore shape~\cite{Bert_1985}:
\begin{equation}\label{eq_Bert}
	\mathcal{M} = \mathcal{M}_0\left(1-\frac{\phi}{\phi_{max}}\right)^{\phi_{max}K}.
\end{equation}
Here, $K$ is the dimensionless parameter related to the linear size of the pores. A generalized description of mechanical properties in terms of porosity $\phi$ and the average linear size of pores $\bar{l}$ has been proposed in Refs.~\cite{Galimzyanov_2023,Nikiforov_2024_2}:
\begin{equation}\label{eq_model1}
	\mathcal{M}(\bar{l},\,\phi)=\mathcal{M}_{0}\left(\frac{\bar{l}_{0}}{\bar{l}}\right)^{\gamma\phi}(1-\phi)^{n\left[1-\left(\bar{l}_{0}/\bar{l}\right)^{\lambda}\right]}.
\end{equation}
In this equation, $\bar{l}_0$ is the average size of point defects in monolithic NiTi; $n$, $\gamma$ and $\lambda$ are the positive parameters. For the porous NiTi alloy, it was shown that Eq.~(\ref{eq_model1}) accurately describes the mechanical properties for a wide range of parameters $\bar{l}$ and $\phi$. 

Despite significant progress in studying the structure and the mechanical properties of porous metallic alloys, comprehensive investigations that simultaneously consider both pore size and interpore partition thickness are still lacking. Such studies are crucial because they provide insights into how structural characteristics influence material behavior across various scales -- from nanometer-sized porous systems to samples with millimeter-scale pores. Therefore, identifying relationships between the structure and the mechanical properties of materials with pores and interpore partitions of arbitrary sizes appears to be a promising task. To solve this task, the present work involves experimental and simulation studies using microporous and nanoporous NiTi samples as examples.

\section{Methods: Experiment and Simulation}\label{sec2}

Experimental study was carried out on porous samples obtained by sintering of NiTi powders with particle sizes from $100$ to $200$~$\mu$m. The sintering procedure consists of heating to a specific temperature, maintaining that temperature for a set duration (isothermal holding) and subsequently cooling. In this study, loose powder was used specifically because the research focuses on porous NiTi; compacted powder preforms were not employed. The sintering of NiTi-based powder leads to a reduction in porosity. At the holding temperature $1528$~K, a melt forms within the powder system, creating contacts between individual powder particles. As a result, the centers of the particles can move closer together, causing shrinkage. In some cases, the used NiTi powders may an increased amount of the secondary phase Ti$_2$Ni (26 wt.\%), which has the melting temperature $\approx1228$~K -- significantly lower than the holding temperature $1528$~K. In such cases, the volume of the liquid phase increases, which further contributes to a reduction in porosity. In addition, there is a small amount of the nickel-rich phase TiNi$_3$ ($3$ wt.\%) and the metastable phase Ti$_3$Ni$_4$ ($7$ wt.\%).

\begin{figure}[h]
	\centering
	\includegraphics[width=0.6\linewidth]{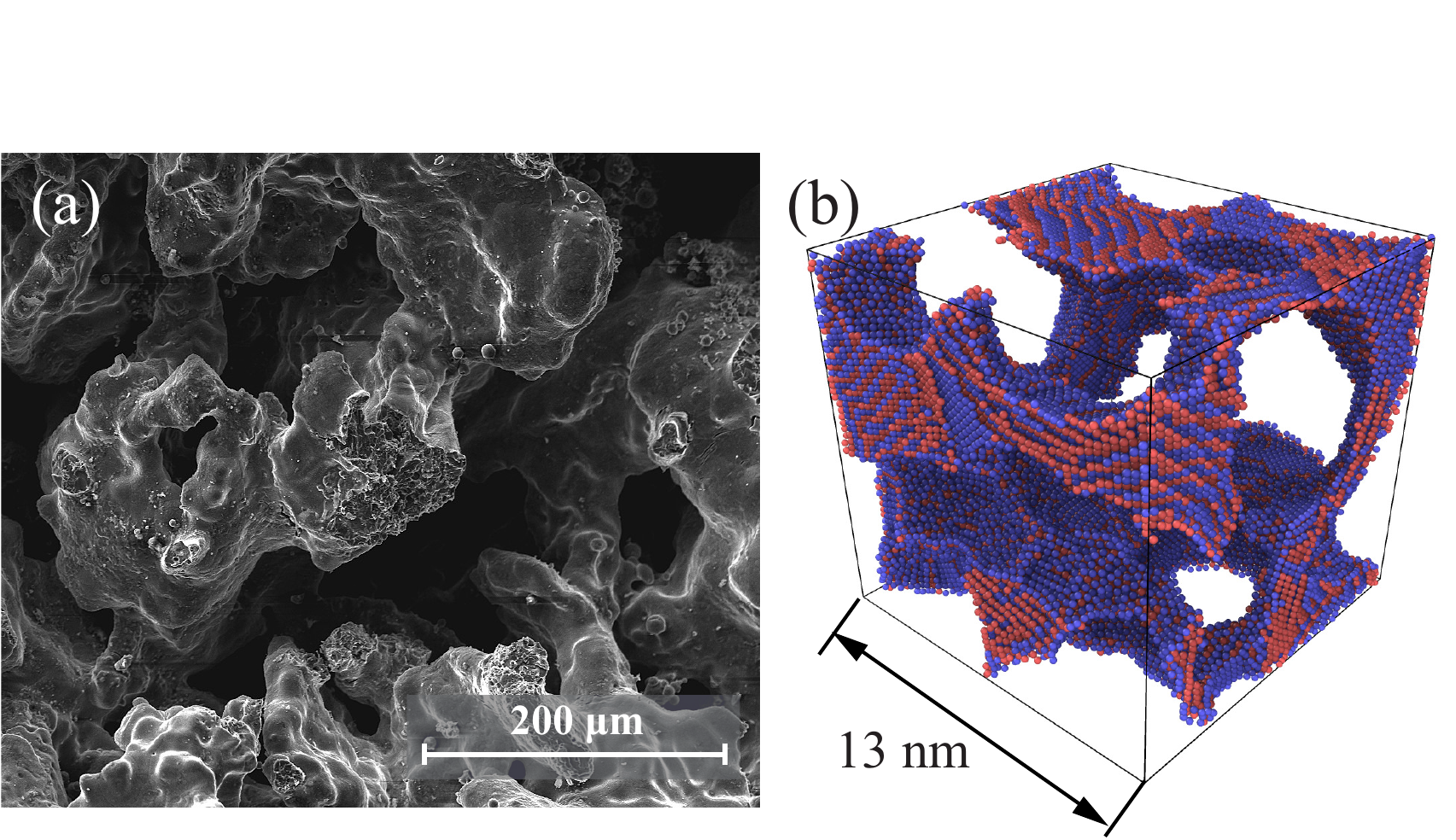}
	\caption{(a) SEM image of experimentally obtained porous NiTi with the porosity $\phi=0.55$. (b) System with the porosity $\phi=0.55$ obtained from molecular dynamics simulation, where nickel atoms are highlighted in red and titanium atoms in blue.}
	\label{fig_1}
\end{figure}

Sintering was carried out in the SNVE-1.31/16-I4 electric vacuum furnace for $15$~min at the temperature $1528\pm5$~K and the pressure $6.65\pm0.001$~Pa with the average heating rate $10$~K/min. The pressure in the furnace is achieved by a two-stage pumping system comprising two backing pumps and one diffusion pump. Quartz tubes, sealed at one end, were used as molds for sintering, while the opposite end was closed with a porous NiTi plug. The final samples have a cylindrical shape with the diameter $11$--$13$~mm and the length $65$--$80$~mm, as well as a regular porous structure with the lowest possible degree of shrinkage [see Fig.~\ref{fig_1}(a)]. This cylindrical shape made it possible to cut out samples using electrical discharge machining for subsequent mechanical testing. The porosity of the samples is $\phi=0.55$, which was determined using the generally accepted equation $\phi = (1-\rho/\rho_0)$, where $\rho$ is the density of the porous NiTi, $\rho_0$ is the density of the monolithic NiTi~\cite{Nakanishi_2016}. The relative error in porosity determination is $~0.1$\%. Mechanical properties of the porous samples were evaluated at room temperature by tensile testing on the universal electromechanical testing machine Instron 3369 at the strain rate not exceeding $7.5\times10^{-6}$~m/s. The porous structure was studied using the Quanta 3D scanning electron microscope in the secondary electron mode in high vacuum at the accelerating voltage $20$--$30$~kV and the beam diameter $5$--$20$~nm~\cite{Anikeev_2020,Marchenko_2020,Galimzyanov_2023}.

Molecular dynamics simulations were performed for porous NiTi with crystalline solid matrix using the LAMMPS software~\cite{Reed_2003,Stukowski_2009}. The system was brought to a thermodynamic equilibrium state at the temperature $300$~K and the pressure $1$~atm for $100$~ps. The relaxation of the system during this time allows one to obtain a stable porous system. The energy and interaction forces between atoms are given through the 2NN MEAM potential~\cite{Ko_2015,Tsygankov_Galimzyanov_Mokshin_2022,Galimzyanov_2020}:
\begin{equation}\label{eq_2nnmeam_pot}
	U = \sum_{i=1}^{N}\left[F_{i}(\rho_{i})+\frac{1}{2}\sum_{j\neq i}^{N}S_{ij}u_{ij}(r_{ij})\right].
\end{equation}
Here, $U$ is the energy of the whole system; $F_i(\rho_i)$ is the embedding energy of the $i$-th atom in the electron density $\rho_{i}$; $S_{ij}$ and $u_{ij}$ are the screening and interatomic interaction functions between $i$-th and $j$-th atoms at distance $r_{ij}$; $N$ is the number of atoms in the system. The cutoff radius of the interaction potential is $5$~\AA. We consider the porous samples with the following porosity: $\phi = 0.535$, $0.55$, $0.65$ and $0.75$. The number of atoms in the NiTi alloy depends on $\phi$: we have $79\,000$ atoms ($39\,500$ atoms of Ni, $39\,500$ atoms of Ti) at $\phi=0.535$, there are $75\,000$ atoms at $\phi=0.55$, $62\,000$ atoms at $\phi=0.65$ and $41\,500$ atoms at $\phi=0.75$. The porosity $\phi$ is calculated using the equation $\phi = (1-\rho/\rho_0)$~\cite{Nakanishi_2016}. The pore generation algorithm was used to obtain a nanoporous structure with open pores~\cite{Nikiforov_2024,Nikiforov_2023_2}. This algorithm allows one to create a porous system with given linear sizes, porosity and geometry of pores by cutting voids at various random locations in monolithic NiTi, as shown in Fig.~\ref{fig_1}(b). The calculation of mechanical properties is carried out through tensile strain simulations with the strain rate $5\times10^9$~s$^{-1}$. This rate is typical for molecular dynamics simulations~\cite{Herman_2020,Li_2024}. The maximum tensile strain is $\varepsilon=0.5$.

\section{Results and Discussions}\label{sec3}

\subsection{Estimation of porous structure parameters}

Experimentally, the pore-size distribution $P(l)$ and the size distribution of interpore partitions $P(d)$ were obtained using the stereometric method of random section planes~\cite{Saltykov_1976}. This method involves preparing metallographic specimens by cutting a single slice for each workpiece. Each slice is made at different angles. The final distributions $P(l)$ and $P(d)$ were obtained based on measurements of the linear size of pores and interpore partitions for each metallographic sample.

\begin{figure}[h]
	\centering
	\includegraphics[width=0.6\linewidth]{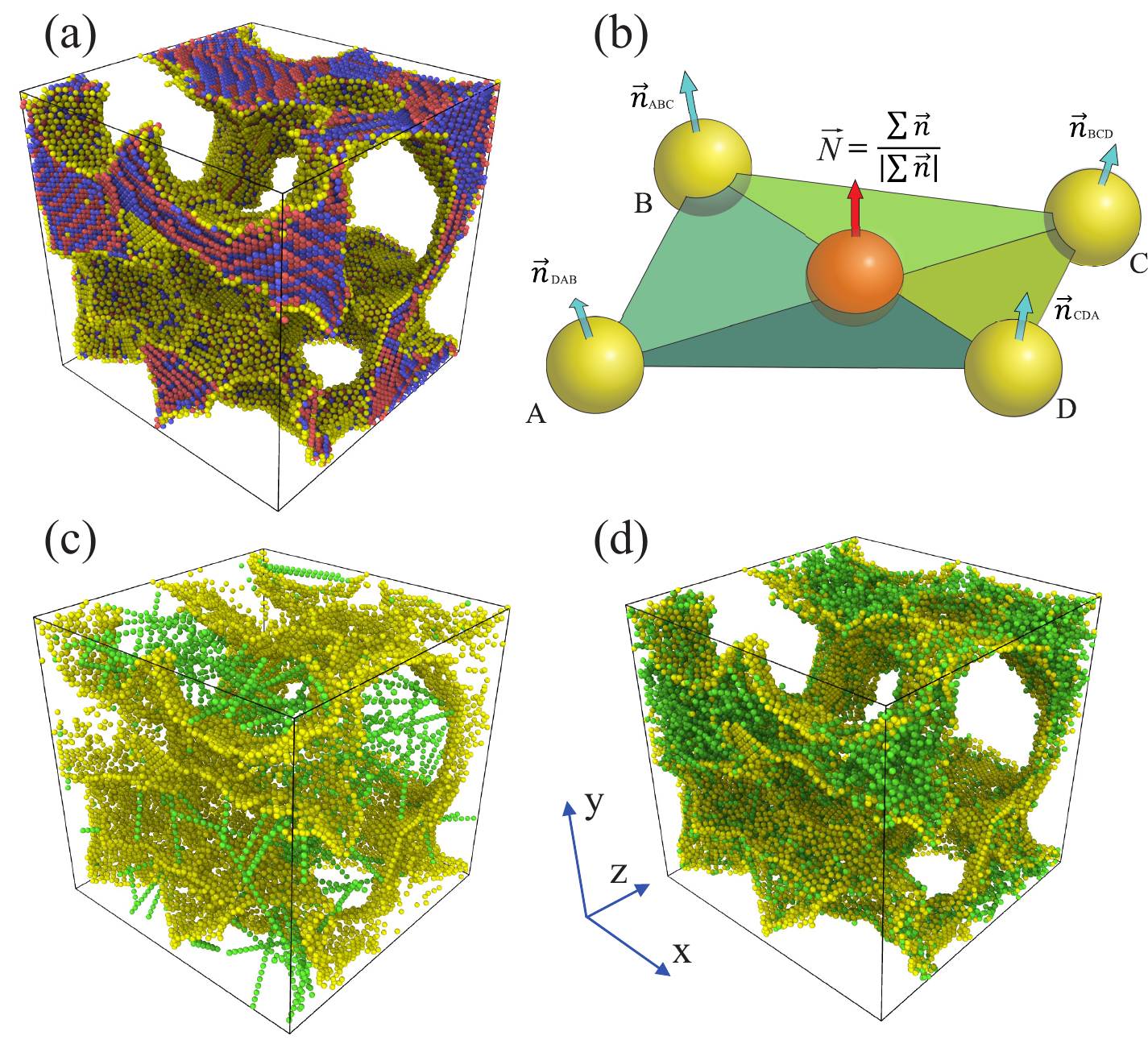}
	\caption{(a) Porous sample with surface atoms marked in yellow. (b) Schematic illustration of the average normal $\vec{N}$ to the surface point, where the center of the selected atom is located (orange sphere). (c) Illustration of the method for estimating the linear size of pores. (d) Illustration of the method for estimating the thickness of interpore partitions.}
	\label{fig_2}
\end{figure}

To estimate the size distribution of pores and interpore partitions on the basis of simulation data, a novel approach is proposed in this study. According to this approach, for each local pore surface region formed by an arbitrary surface atom and its four nearest surface neighbors [see Fig.~\ref{fig_2}(a)], all possible planes are constructed. For each plane, a normal $\vec{n}$ is found. The average normal $\vec{N}$ to a selected local region is calculated by normalizing the sum of normal vectors $\vec{n}$ of the individual planes, as shown in Fig.~\ref{fig_2}(b).
The next step involves measuring the distance from a selected atom located on the pore surface to the opposite surface along the normal to the local region. The distances are measured within the void space to obtain the pore-size distribution $P(l)$ and within the solid phase to calculate the size distribution of interpore partitions $P(d)$ [see Figs.~\ref{fig_2}(c) and~\ref{fig_2}(d)].

\begin{figure*}[h!]
	\centering
	\includegraphics[width=0.8\linewidth]{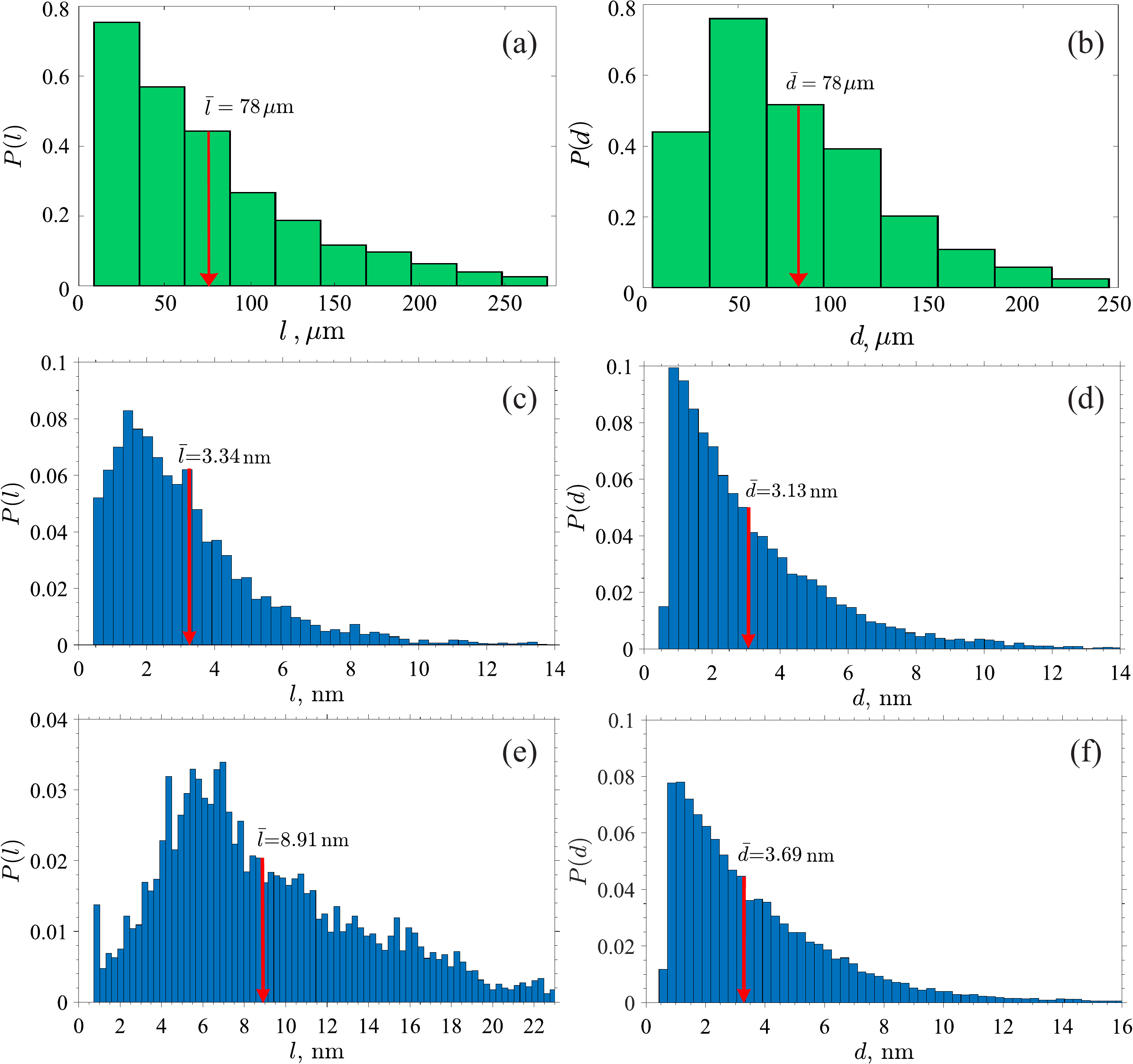}
	\caption{(a) Size distribution of pores $P(l)$ and (b) Size distribution of interpore partitions $P(d)$ obtained experimentally for samples with the porosity $\phi=0.55$. Distributions $P(l)$ and $P(d)$ obtained by simulation for samples with the porosity $\phi=0.55$ (c, d) and $\phi=0.75$ (e, f). These distributions are normalized so that $\sum P(l)=1$ and $\sum P(d)=1$.} \label{fig_3}
\end{figure*}

Figure 3 shows the distributions $P(l)$ and $P(d)$ obtained from the experimental and simulation data. All these distributions are close to a log-normal form. The shape of the $P(l)$ distribution obtained from the experiment is in good agreement with the results of other empirical works related to the study of porous NiTi~\cite{Samal_2025}. The experimental porous samples have a surface with predominantly positive curvature. This case corresponds to a pronounced peak in the distribution $P(d)$ and has no peak in the case of the distribution $P(l)$ [Figs.~\ref{fig_3}(a) and~\ref{fig_3}(b)]. In comparison, the samples obtained by cutting out ellipsoids have a clearly negative surface curvature. Therefore, the simulated pore-size distribution differs from the experimental $P(l)$ and has a pronounced peak, whereas the distribution $P(d)$ is close to the experimental $P(d)$ [see Figs.~\ref{fig_3}(c)--\ref{fig_3}(f)]. Using the distributions $P(l)$ and $P(d)$, the average size of pores $\bar{l}$ and the average thickness of interpore partitions $\bar{d}$ were determined as follows:
\begin{equation}\label{av_l}
	\bar{l}=\frac{\sum P(l)\cdot l}{\sum P(l)},
\end{equation}
\begin{equation}\label{av_d}
	\bar{d}=\frac{\sum P(d)\cdot d}{\sum P(d)}.
\end{equation}
For the considered systems, the calculated values of $\bar{l}$ and $\bar{d}$ are given in Table~\ref{tab01}.

For the model samples, a monotonic increase in the ratio $\bar{l}/\bar{d}$ with increasing $\phi$ was found. The size of pores increases relative to the thickness of the interpore partitions as the void space increases. Although such a trend was also found for experimental samples~\cite{Khodorenko_2014, Marchenko_2022, Choudhari_2013}, this tendency is not absolute. For example, for porous NiTi-based materials at $\phi=0.6$, the ratio $\bar{l}/\bar{d}\approx1.5$ can be found~\cite{Marchenko_2022}, whereas for $\phi=0.64$ the ratio $\bar{l}/\bar{d}$ is $\approx1.38$~\cite{Anikeev_2024}. Also, at $\phi=0.67$ the ratio~$\bar{l}/\bar{d}$ is $\approx1.6$~\cite{Marchenko_2022}, whereas at $\phi=0.75$ we have $\bar{l}/\bar{d}\approx1.18$ according to Ref.~\cite{Khodorenko_2014}. The decrease in the ratio~$\bar{l}/\bar{d}$ with increasing porosity $\phi$ is explained by significant differences in the synthesis protocol.

\subsection{General equation for describing mechanical properties}

\begin{figure}[h!]
	\centering
	\includegraphics[width=0.8\linewidth]{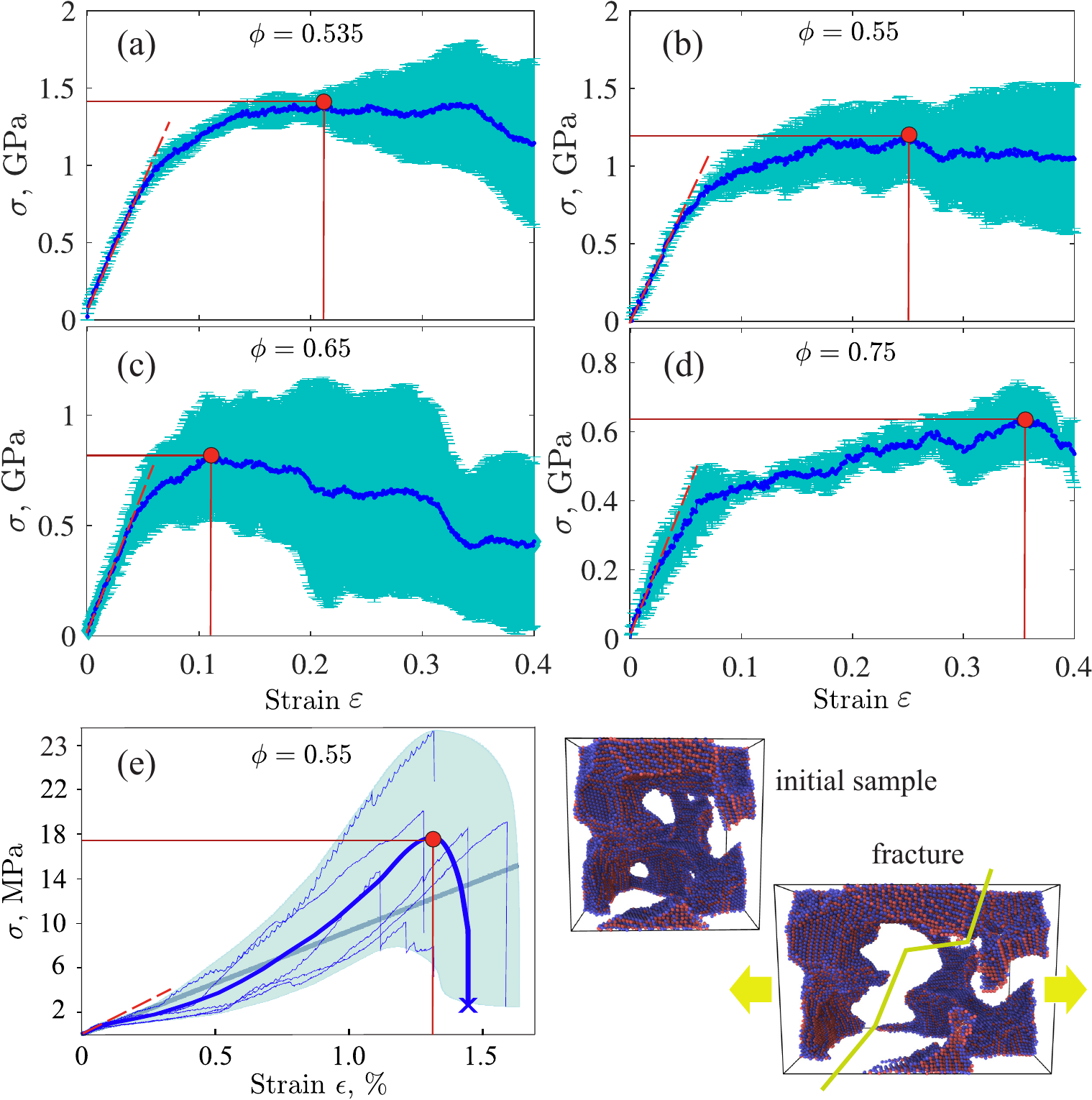}
	\caption{Simulation stress-strain curves for porous NiTi with the porosity (a) $0.535$, (b) $0.55$, (c) $0.65$ and (d) $0.75$. (e) Experimental stress-strain curves for NiTi at the porosity $0.55$~\cite{Galimzyanov_2023}. The ultimate tensile strength and the corresponding strain are indicated by red markers and lines.}
	\label{fig_4}
\end{figure}

The main mechanical properties of the porous NiTi samples, such as the Young's modulus $E$, the yield strength $\sigma_y$ and the ultimate tensile strength $\sigma_f$, were determined from the obtained stress-strain curves [see Fig.~\ref{fig_4}]. The modulus $E$ was determined from the slope of the linear section of the stress-strain curve at small strains, whereas the yield strength $\sigma_y$ was defined as the stress at the residual relative strain $0.002$. The ultimate tensile strength $\sigma_f$ corresponds to the maximum stress that a system can withstand under tension before it begins to fail. This stress is not the same as the stress at which failure actually occurs. The strain ranges are being chosen to cover both the elastic and fracture regimes. The sizes of these strain ranges differ significantly for situations with the characteristic pore size. Thus, the total strain scale is about $1.5$\% for microporosity (an experiment), and about $20$\% for nanoporosity (molecular dynamics simulations). 
The presence of noise and scatter in stress-strain curves is to be expected for porous systems~\cite{Weaver_Yin_2025}. The stress-strain curves in Fig. 4 represent the averaged results from independent runs/experiments. Although these averaged results are not perfectly smooth and exhibit some fluctuations, they allow for the determination of clear values for the key mechanical characteristics under consideration. Increasing the statistics -- which can lead to smoother curves -- is unlikely to alter the results.

The primary aim of the present work is to develop a generalized model that describes the mechanical properties of porous NiTi over a wide range of porosity and pore sizes: from a situation with micrometer-sized pores that is experimentally accessible to a situation with nanometer-sized pores that is well suited to investigation by molecular dynamics simulations. The present study considers the isotropic case. Namely, it is assumed here that pores are distributed uniformly and the concept of an average quasi-spherical shape can be applied. Evidently, this is a simplified treatment. It seems reasonable to begin the construction of a generalized model for the mechanical properties of porous samples with this specific case. To develop such a model, it is both necessary and sufficient to use just two parameters that describe the porous structure: the characteristic average scales of the pores and the interpore partitions. Note that this approach already generalizes the known models, in which a porous material is typically characterized by only a single parameter -- the porosity. We assume that the average linear pore size $\bar{l}$ and the average thickness of interpore partitions $\bar{d}$ are sufficient for constructing a generalized model. Here, it is necessary to derive an equation relating the set of mechanical properties $\mathcal{M}=\{E,\,\sigma_y,\,\sigma_f\}$ to the quantities $\bar{l}$ and $\bar{d}$. This equation for $\mathcal{M}(\bar{l},\bar{d})$ must satisfy the following two conditions. First, if the pore size significantly exceeds the thickness of the interpore partitions ($\bar{l}\gg\bar{d}$), then the system should tend toward a highly porous state. Consequently, the strength characteristics must tend to zero $\mathcal{M}\rightarrow0$. On the other hand, when $\bar{d}\gg\bar{l}$, the transition of the porous system into a monolith occurs. As a result, the values of the mechanical properties must converge towards those of the monolithic NiTi. Secondly, the values of the mechanical characteristics should decrease with increasing $\bar{l}$ at the fixed porosity $\phi = \text{const}$~\cite{Kolesnikova_2017,Torres_2017,Galimzyanov_2023}. Here, it is important to discuss the relationship between the following parameters: porosity, pore size and interpore partition thickness. Porosity determines the volume ratio of solid to empty phases in a material. This ratio can be characterized using $\bar{l}$ and $\bar{d}$. It can be assumed that porosity remains constant with increasing $\bar{l}$ and $\bar{d}$ at $\bar{l}/\bar{d} = \text{const}$. It follows that the mechanical properties $\mathcal{M}$ will decrease with increasing pore size $\bar{l}$, provided that $\bar{l}/\bar{d} = \text{const}$. Taking into account all of the above, we obtain the following generalized equation: 
\begin{equation}\label{eq_empir_model}
	\mathcal{M}(\bar{l},\,\bar{d})=\mathcal{M}_0\frac{1}{1+b\frac{\bar{l}^{a}}{\bar{d}}}.
\end{equation}
Here, $\mathcal{M}_0=\{E_{0},\sigma_{y0},\sigma_{f0}\}$ denotes the corresponding mechanical properties of monolithic NiTi. The parameter $a$ takes values greater than unity ($a>1$), and is responsible for the decrease in the values of mechanical properties with increasing $\bar{l}$. The quantity $b$ has the dimension $[\text{nm}^{1-a}]$, which makes the term $b\bar{l}^a/\bar{d}$ dimensionless. From a physical point of view, the parameter $b$ indicates the sensitivity of the mechanical properties of the porous NiTi to the introduction of porosity. The higher $b$, the more susceptible the system is to the introduction of defects due to the presence of pores. For porous NiTi, we found that in the case of Young's modulus these parameters are $a\simeq1.116$ and $b\simeq3.02\,\text{nm}^{1-a}$. For the yield strength $\sigma_y$ we have $a\simeq1.65$ and $b\simeq0.08\,\text{nm}^{1-a}$, while for the ultimate tensile strength $\sigma_f$ we get $a\simeq1.6$ and $b\simeq0.25\,\text{nm}^{1-a}$. 

Note that Eq.~(\ref{eq_empir_model}) is applicable only to the mechanical characteristics of the considered porous NiTi as determined by tensile testing. In its current form, Eq.~(\ref{eq_empir_model}) cannot be extended to other alloys or types of materials, nor to other modes of deformation (for example, compression, torsion, or bending). There are fundamental differences in the physics of fracture among different types of materials, such as metals, ceramics, and polymers. It is assumed that the proposed model is also applicable to other porous metallic systems, provided that their mechanical response under tension is similar to that observed for porous NiTi. In ceramics, plastic deformation is practically absent and fracture is brittle: stress concentrations at the pore surfaces immediately initiate cracks, whereas in metals a plastic zone forms around the pores and thereby reduces these stress concentrations. Consequently, for ceramics, even a slight increase in the average linear pore size $\bar{l}$ (or a decrease in the average thickness of the interpore partitions $\bar{d}$) leads to a pronounced reduction in strength. For ceramics, the parameters in Eq.~(\ref{eq_empir_model}) may be overestimated, and the quantities included this equation may require redefinition. The fracture physics of porous polymers depends primarily on temperature and on the structure of the solid matrix. Below the glass transition temperature $T_g$, polymers are typically rigid and brittle, and their deformation is predominantly elastic. Above $T_g$, porous polymers undergo a transition to a highly elastic state, in which large deformations, relaxation, and possible pore collapse become significant. Therefore, for porous polymers, Eq.~(\ref{eq_empir_model}) must take into account temperature- and strain-dependent parameters.

\begin{table}[h]
	\caption{Parameters and mechanical properties of porous NiTi obtained from simulation and experiment: porosity $\phi$, average pore size $\bar{l}$, average thickness of interpore partitions $\bar{d}$, Young's modulus $E$, yield strength $\sigma_y$, ultimate tensile strength $\sigma_f$.}\label{tab01}
	\begin{tabular}{@{}llllllll@{}}
		\hline
		& $\phi$ & $\bar{l}$, nm & $\bar{d}$, nm & $\bar{l}/\bar{d}$ & $E$, GPa & $\sigma_y$, GPa & $\sigma_f$, GPa \\
		\hline
		&    $0.535$      & $3.52\pm0.1$ &  $3.62\pm0.2$ & $0.97$ & $16.2\pm0.37$ & $0.83\pm0.15$ & $1.4\pm0.3$ \\
		MD    &    $0.55$   & $3.34\pm0.35$ &  $3.13\pm0.12$ & $1.07$ & $15\pm1.7$ & $0.7\pm0.24$ & $1.1\pm0.4$ \\
		&    $0.65$       & $7.13\pm0.34$ &  $4.13\pm0.14$ & $1.73$ & $12.6\pm3.15$ & $0.6\pm0.23$ & $0.8\pm0.32$ \\
		&    $0.75$       & $8.91\pm1.4$ &  $3.69\pm0.86$ & $2.41$ & $5.56\pm0.47$ & $0.344\pm0.015$ & $0.63\pm0.15$\\
		\hline
		Exp    &    $0$      &  $-$ &  $-$ & $-$ & $75\pm10$ & $0.9\pm0.1$ & $1.9\pm0.3$ \\
		&    $0.55$       & $(7.8\pm0.4)\cdot10^4$ &  $(7.8\pm0.3)\cdot10^4$ & $1$ & $5.85\pm0.8$ & $0.004\pm0.003$ & $0.02\pm0.01$ \\
		\hline
	\end{tabular}
\end{table}

\begin{figure}[h!]
	\centering
	\includegraphics[width=0.8\linewidth]{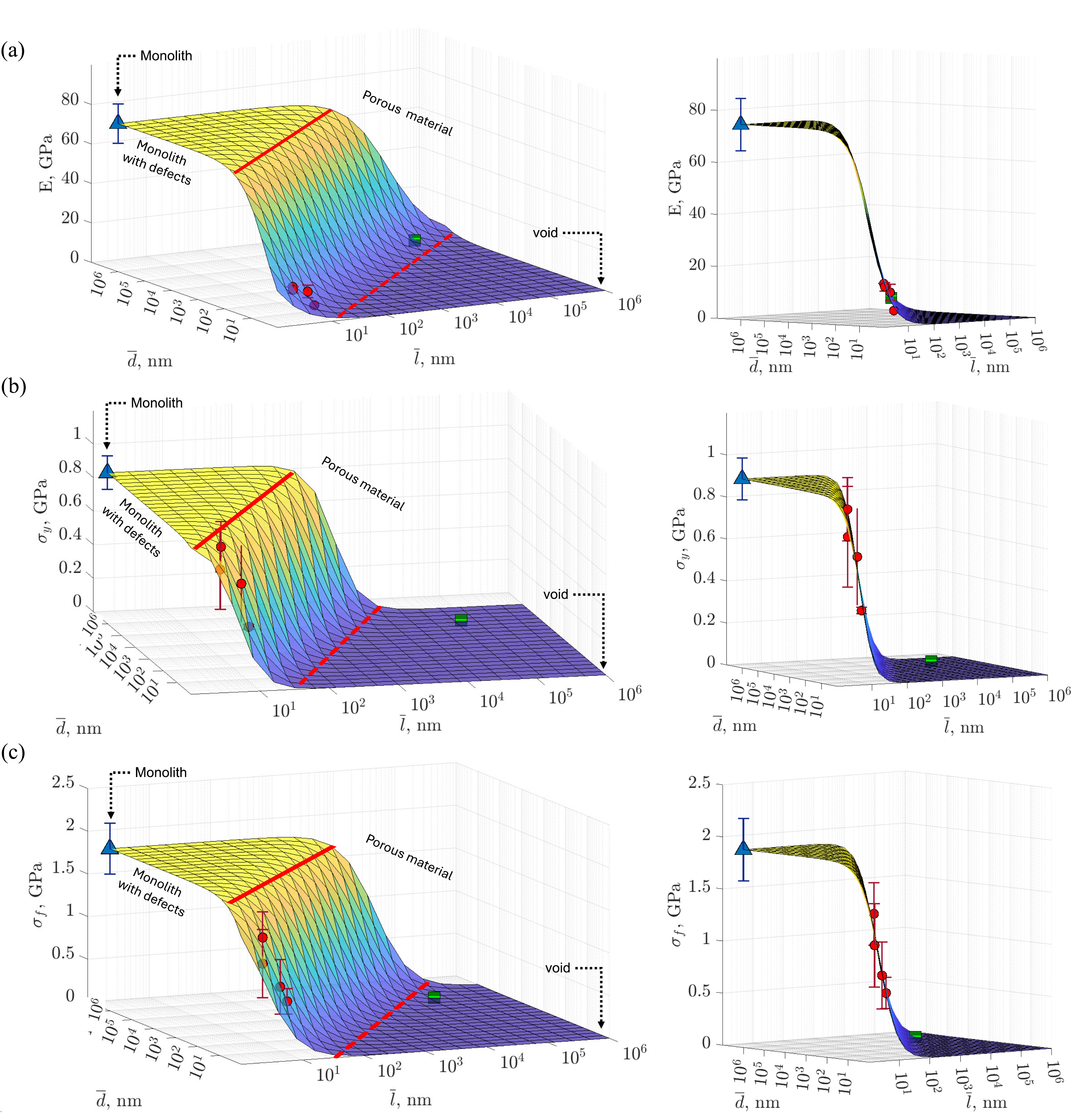}
	\caption{Dependencies of the Young's modulus $E$ (a), the yield strength $\sigma_y$ (b) and the ultimate tensile strength $\sigma_f$ (c) on $\bar{l}$ and $\bar{d}$. The $\bar{l}$ and $\bar{d}$ axes are plotted on logarithmic scale. The simulation results are shown as red circles, the experimental data as green squares, and the data for the monolithic NiTi as blue triangles. The solid red line separates the low-porosity and medium-porosity regions for NiTi, while the dashed line marks the boundary between medium-porosity and high-porosity NiTi.} \label{fig_5}
\end{figure}

The mechanical properties of NiTi as functions of $\bar{l}$ and $\bar{d}$ are accurately described by Eq.~(\ref{eq_empir_model}). By approximating the resulting values of the Young's modulus, the yield strength, and the ultimate tensile strength, we obtain three distinct surfaces: $E(\bar{l},\,\bar{d})$, $\sigma_y(\bar{l},\,\bar{d})$ and $\sigma_f(\bar{l},\,\bar{d})$, as depicted in Fig.~\ref{fig_5}:
\begin{itemize}
	\item Region I corresponds to a system close to the monolithic NiTi. Here, the conditions $\mathcal{M}\approx\mathcal{M}_0$ and ${b\bar{l}^{a}}/{\bar{d}}\leq0.06$ are satisfied. In this region, the NiTi alloy may contain defects.
	\item Region II corresponds to porous NiTi, whose mechanical properties vary within the range $0.04\mathcal{M}_0<\mathcal{M}<0.94\mathcal{M}_0$. The transition from Region I to Region II begins with the accumulation of a specific critical number of defects (pores) and an increase in their average linear sizes. As a result, the mechanical properties become more sensitive to changes in the structure of the porous NiTi.
	\item Region III corresponds to the highly porous NiTi satisfying the conditions $\mathcal{M}<0.04\mathcal{M}_0$ and ${b\bar{l}^{a}}/{\bar{d}}>30$. Samples in this region generally exhibit relatively weak mechanical properties due to a high volume fraction of pores.
\end{itemize}

It is interesting to consider how Eq.~(\ref{eq_empir_model}) describes the change in the mechanical properties $\mathcal{M}=\{E,\,\sigma_y,\,\sigma_f\}$ in two limiting cases: the monolithic NiTi and the highly porous NiTi. In the case of the monolithic NiTi, where the pore sizes are comparable to the sizes of point defects (i.e., $\bar{l}\ll\bar{d}$), equation (\ref{eq_empir_model}) can be expanded in the Maclaurin series to the first significant power:
\begin{equation}\label{new_eq_low}
	\mathcal{M}(\bar{l},\,\bar{d})=\mathcal{M}_{0}\left(1-b\frac{\bar{l}^a}{\bar{d}}\right).
\end{equation}
Taking into account that the volume of the porous system is constant, the change in $\bar{d}$ can be neglected. According to the measurement results, the yield strength $\sigma_y$ and the ultimate tensile strength $\sigma_f$ exhibit a wide range of values for situations with varying porosity. This differs from what is observed for the Young’s modulus $E$. The values of the modulus $E$ for the cases with different porous morphologies (covering both nanoporous and microporous structures) fall within a narrow range that is significantly far from the Young’s modulus value for monolithic NiTi. Apparently, the modulus $E$ changes significantly in the presence of defects (for example, point defects), when the sample is not yet porous as such. In the limit of porous NiTi samples with high porosity and small thickness of the interpore partitions (i.e., $\bar{l}\gg\bar{d}$), Eq.~(\ref{eq_empir_model}) can be represented as follows:
\begin{equation}\label{new_eq_high}
	\mathcal{M}(\bar{l},\,\bar{d}) = \mathcal{M}_0\frac{\bar{d}}{b\bar{l}^a}.
\end{equation}
At a constant volume of the porous system and an insignificant change in $\bar{l}$, the mechanical properties will be directly proportional to the thickness of the interpore partitions $\mathcal{M}\sim\bar{d}$.

The obtained Eq.~(\ref{eq_empir_model}) has the following important features. First, this equation contains only two variables $\bar{l}$ and $\bar{d}$. Second, this equation correctly describes the mechanical properties over the entire range of porosity and over the range of average linear sizes of pores and interpore partitions: from the nanoscale to the millimeter scale. Third, Eq.~(\ref{eq_empir_model}) describes the dependence of mechanical properties on the parameters of the porous structure. Eq.~(\ref{eq_model1}) is the closest analogue of Eq.~(\ref{eq_empir_model}) for describing the same mechanical properties of porous systems $\mathcal{M}=\{E,\,\sigma_y,\,\sigma_f\}$. The main difference between Eqs.~(\ref{eq_empir_model}) and (\ref{eq_model1}) is in the arguments of the functions. Eq.~(\ref{eq_empir_model}) includes the function $\mathcal{M}(\bar{l},\,\bar{d})$, while in Eq.~(\ref{eq_model1}) we have $\mathcal{M}(\bar{l},\,\phi)$, where $\phi$ is the porosity. Despite the differences in arguments, both equations take into consideration the volume ratio of the pore and solid matrix. Eq.~(\ref{eq_model1}) most precisely takes into account the volume ratio of phases due to the contribution of porosity $\phi$. In turn, Eq.~(\ref{eq_empir_model}) takes into account structural features to a greater extent due to the contribution of the thickness of the interpore partitions $\bar{d}$. Compared to Eq.~(\ref{eq_model1}), the independent arguments of Eq.~(\ref{eq_empir_model}) simplify the analysis and enhance understanding of the influence of the porous NiTi structure on mechanical properties.

It should be noted that although the Young's modulus, the yield strength, and the ultimate tensile strength characterize different aspects of a material such as elasticity and strength, all these mechanical properties belong to the same category and are stress characteristics. The fact that all these characteristics are reproduced by a general-form equation is confirmed by empirical data.  As it turns out, there is a specific equation for each mechanical quantity; however, all such equations follow the form of Eq.~(\ref{eq_empir_model}). In our view, this is a significant result. Moreover, there are other known unified equations such as the unified power-law and exponential equations that describe the Young's modulus, the shear modulus, the bulk modulus, the yield strength, the ultimate tensile strength and the flow stress for materials with varying degrees of porosity~\cite{Ji_Gu_2006}. These equations extend the classical models proposed by Balshin, Duckworth, Rossi, Ramakrishnan~\cite{Rossi_1968,Ramakrishnan_1990}.

\section{Conclusion}

Thus, the main results of the present work are as follows:
\begin{enumerate}
	\item A generalized model [Eq.~(\ref{eq_empir_model})] has been proposed to describe the Young’s modulus, yield strength and ultimate tensile strength of porous NiTi across a wide range of porosity: from a situation with micrometer-sized pores that is experimentally accessible to a situation with nanometer-sized pores that is well suited to investigation by molecular dynamics simulations.
	\item Porous NiTi samples with micrometer-sized pores were produced by powder sintering, in which the sintering parameters were optimized to ensure the formation of a regular porous structure. NiTi samples with nanometer-sized pores were created using a pore-generation algorithm employed in molecular dynamics simulations for the construction of a specified porous structure.
	\item In both the experiments and the molecular dynamics simulations, NiTi samples with varying degrees of porosity were subjected to uniaxial tension. Stress-strain curves were obtained for these samples, with strain ranges selected to cover both elastic deformation and fracture regimes.
	\item The most probable values of the Young’s modulus, yield strength and ultimate tensile strength were determined for samples containing micrometer- and nanometer-sized pores.
	\item Estimates were made for the average linear pore size $\bar{l}$ and the average thickness of interpore partitions $\bar{d}$; these serve as input parameters for the proposed model. The values of $\bar{l}$ and $\bar{d}$ were derived from the size distributions of the pores and interpore partitions calculated for situations with different pore sizes.
\end{enumerate}
The obtained results significantly expand the understanding of the relationship between the structure and mechanical properties of porous NiTi and can be used in the development of new materials based on it for applications in aviation, biomedical devices and innovative technologies.

\section*{Acknowledgement}
This work was funded by a grant from the Academy of Sciences of the Republic of Tatarstan provided to higher education institutions, scientific and other organizations to support human resource development plans in terms of encouraging their research and academic staff to defend doctoral dissertations and conduct research activities (Agreement No. 12/2025-PD-KFU dated December 22, 2025).

\bibliographystyle{unsrt}

\end{document}